\documentclass[aps,prd,preprint,nofootinbib,superscriptaddress]{revtex4-2}
\usepackage{amsmath,amssymb,bm}
\usepackage{booktabs}
\usepackage{tikz}
\usetikzlibrary{arrows.meta,decorations.markings,decorations.pathmorphing}
\usepackage[colorlinks=true,linkcolor=blue,citecolor=blue,urlcolor=blue]{hyperref}
\usepackage{array}[=2016-10-06]
\newcolumntype{L}[1]{>{\raggedright\arraybackslash}m{#1}}
\newcolumntype{C}[1]{>{\centering\arraybackslash}m{#1}}

\definecolor{photonink}{RGB}{178,96,20}
\definecolor{gluonink}{RGB}{25,81,142}
\tikzset{
 tau fermion/.style={line width=0.55pt,
  postaction={decorate},
  decoration={markings,mark=at position 0.55 with
   {\arrow{Stealth[length=2.8pt,width=2.6pt]}}}},
 tau photon/.style={color=photonink,line width=0.55pt,decorate,
  decoration={snake,amplitude=1.1pt,segment length=3.7pt}},
 tau gluon/.style={color=gluonink,line width=0.55pt,decorate,
  decoration={coil,amplitude=1.5pt,segment length=3.7pt,aspect=0.65}}
}
\newcommand{\ForwardTauPanel}[3]{%
 \begin{tikzpicture}[scale=0.56,line cap=round,line join=round,font=\scriptsize]
  \useasboundingbox (-3.35,-2.05) rectangle (3.35,1.95);
  \coordinate (A) at (-1.45,0);
  \coordinate (B) at (1.45,0);
  \coordinate (T) at (-2.10,0);
  \coordinate (D) at (-0.70,0.90);
  \coordinate (G) at (0.70,0.90);
  \coordinate (U) at (0.70,-0.90);
  \draw[tau fermion] (-3.05,0)--(A);
  \draw[tau fermion] (B)--(3.05,0);
  \draw[tau fermion] (A)
   .. controls (-1.45,0.45) and (-1.10,0.82) .. (D)
   .. controls (-0.25,1.10) and (0.25,1.10) .. (G)
   .. controls (1.10,0.82) and (1.45,0.45) .. (B);
  \draw[tau fermion] (B)
   .. controls (1.45,-0.45) and (1.10,-0.82) .. (U)
   .. controls (0.25,-1.10) and (-0.25,-1.10) .. (-0.70,-0.90)
   .. controls (-1.10,-0.82) and (-1.45,-0.45) .. (A);
  \draw[tau fermion] (A)--(B);
  \ifnum#2=1\relax
   \draw[tau photon] (T)
    .. controls (-2.10,1.25) and (-0.70,1.30) .. (D);
   \fill (T) circle (1.1pt);
   \fill (D) circle (1.1pt);
   \node[text=photonink] at (-1.85,1.32) {$\gamma$};
  \fi
  \ifnum#3=1\relax
   \draw[tau gluon] (G)--(U);
   \fill (G) circle (1.1pt);
   \fill (U) circle (1.1pt);
   \node[text=gluonink] at (1.05,0.38) {$g$};
  \fi
  \fill (A) circle (2.1pt);
  \fill (B) circle (2.1pt);
  \node at (-2.83,0.33) {$\tau^-$};
  \node at (2.83,0.33) {$\tau^-$};
  \node at (-1.85,-0.34) {$O$};
  \node at (1.85,-0.34) {$O^\dagger$};
  \node at (0,1.37) {$d$};
  \node at (0,-1.37) {$u$};
  \node at (-0.47,0.33) {$\nu_\tau$};
  \node at (0,-1.91) {#1};
 \end{tikzpicture}%
}

\begin{document}

\title{Mixed QCD--QED corrections to inclusive nonstrange hadronic $\tau$ decay}
\author{Hai-Jun Chen}
\affiliation{School of Physics and Materials Science,
Guangzhou University, Guangzhou 510006, China}
\author{Long-Bin Chen}
\email{chenlb@gzhu.edu.cn}
\affiliation{School of Physics and Materials Science,
Guangzhou University, Guangzhou 510006, China}
\author{Zi-Qiang Chen}
\email{chenziqiang13@gzhu.edu.cn}
\affiliation{School of Physics and Materials Science,
Guangzhou University, Guangzhou 510006, China}

\begin{abstract}
We calculate the mixed QCD--QED correction to the inclusive nonstrange hadronic decay width of the $\tau$ lepton in the massless-quark limit.
Using the optical theorem, we relate the decay width to the imaginary part of the forward $\tau\to\tau$ amplitude. 
We evaluate this amplitude at four loops in the low-energy effective theory using the Breitenlohner--Maison--'t~Hooft--Veltman prescription for $\gamma_5$.
We construct local counterterm vertices to renormalize the four-fermion operator in the convention used for the known Wilson coefficient.
Combining the renormalized low-energy result with this coefficient, we obtain the complete $\mathcal{O}(\alpha\alpha_s)$ correction at leading power in $m_\tau^2/M_W^2$.
We incorporate this correction into the decay-width formula used in the Review of Particle Physics.
\end{abstract}

\maketitle
\newpage
\raggedbottom

\section{Introduction}
\label{sec:intro}
Inclusive hadronic $\tau$ decays provide a sensitive probe of QCD and charged-current weak interactions at low energies. 
Comparing theoretical predictions for these decays with experimental measurements gives access to CKM matrix elements and to the strong coupling $\alpha_s$ at the $\tau$ mass scale~\cite{Pich:2016bdg,Evangelista:2023fmt,ExtendedTwistedMass:2024myu}.
Despite the relatively low $\tau$ mass, fits to hadronic spectral data indicate that nonperturbative QCD corrections to the nonstrange inclusive width are small~\cite{Davier:2013sfa}.
Higher-order perturbative corrections to this width are therefore worth computing systematically.

The massless three-flavor QCD contribution to the inclusive hadronic $\tau$ width was analyzed through $\mathcal{O}(\alpha_s^3)$ in Ref.~\cite{Braaten:1991qm} and subsequently extended to $\mathcal{O}(\alpha_s^4)$~\cite{Baikov:2008jh}.
Power-suppressed corrections from virtual charm quarks were also computed through $\mathcal{O}(\alpha_s^3)$~\cite{Larin:1994va}.
The dominant one-loop electroweak correction to this width comes from a large short-distance logarithm $\ln(M_Z/m_\tau)$~\cite{Sirlin:1981ie,Marciano:1988vm}.
The remaining finite, nonlogarithmic term was determined by an explicit one-loop calculation~\cite{Braaten:1990ef}.
The mixed QCD--QED short-distance logarithm at $\mathcal{O}(\alpha\alpha_s)$ is likewise given in Ref.~\cite{Sirlin:1981ie}, and was later incorporated into a renormalization-group analysis of the electroweak corrections~\cite{Erler:2002mv}.

At Born level, and with only QCD corrections included, the leptonic and hadronic parts of the decay factorize.
The hadronic part is determined by two-point correlators of the charged weak quark currents.
QED corrections include virtual photon exchange between the $\tau$ and the quarks, as well as interference between the amplitudes for real photon emission from the $\tau$ and from the quarks. 
These corrections therefore require a simultaneous treatment of the leptonic and hadronic parts.
Mixed QCD--QED effects in the ratio of hadronic to electronic decay widths were estimated using a contour integral of the quark-current correlator, with perturbative coefficients adapted from the calculation of $e^+e^-\to\mathrm{hadrons}$~\cite{Surguladze:1996hx}.
Here we calculate the complete mixed $\mathcal{O}(\alpha\alpha_s)$ correction to the inclusive nonstrange hadronic $\tau$ width in the four-fermion effective theory.
We evaluate the partonic process $\tau^-\to\nu_\tau d\bar u+X_{\gamma,g}$
in the massless-quark limit, with no cuts on the final-state particles.
Here $X_{\gamma,g}$ denotes possible additional photons and gluons.

Using the optical theorem, we obtain the inclusive decay width from the imaginary part of the forward $\tau\to\tau$ amplitude.
At $\mathcal{O}(\alpha\alpha_s)$, this requires a four-loop calculation with two insertions of the four-fermion operator.
A technical issue in the calculation is the self-consistent treatment of $\gamma_5$ in $D$ dimensions, for which we use the Breitenlohner–Maison–'t Hooft–Veltman (BMHV) prescription~\cite{tHooft:1972tcz,Breitenlohner:1977hr}.
We construct local counterterm vertices to renormalize the four-fermion operator in the convention used for the Wilson coefficient of Ref.~\cite{Moretti:2025ghw}.
We then combine the renormalized low-energy factor with this coefficient to obtain the inclusive decay width.

The rest of the paper is organized as follows.
In Section~\ref{sec:calculation}, we introduce the effective theory and describe the calculation of the forward amplitude, including the standard QCD and QED renormalization.
In Section~\ref{sec:renormalization}, we determine the local counterterm
vertices by matching off-shell four-point Green functions.
In Section~\ref{sec:results}, we present the decay width and incorporate the new correction into the standard phenomenological expression.
We conclude in Section~\ref{sec:conclusion}.
The numerical results for the master integrals are provided in Appendix~\ref{app:integrals}. 
Details of the four-point matching calculation are provided in Appendix~\ref{app:evanescent}.

\section{Effective theory and forward amplitude}
\label{sec:calculation}
In the Standard Model, the partonic decay $\tau^-\to\nu_\tau d\bar u$ proceeds via $W$-boson exchange.
Since $M_W\gg m_\tau$, large logarithms arise in higher-order electroweak corrections.
We therefore work in a low-energy effective theory, in which these logarithms can be resummed by renormalization-group evolution of the Wilson coefficient.
At leading power in $m_\tau^2/M_W^2$, the effective Hamiltonian reads
\begin{equation}
 \mathcal H_{\rm eff} =2\sqrt{2}\,G_F V_{ud}^{*} C(\mu) \left(\bar\nu_\tau\gamma_\mu\frac{1-\gamma_5}{2}\tau\right) \otimes\left(\bar d\gamma^\mu\frac{1-\gamma_5}{2}u\right)   +\mathrm{h.c.},
 \label{eq:heff}
\end{equation}
where $G_F$ is the Fermi constant, $V_{ud}$ is the CKM matrix element, and $C(\mu)$ is the perturbatively calculable Wilson coefficient.

Neglecting the masses of the final-state fermions, we write the inclusive nonstrange decay width as
\begin{equation}
 \Gamma_{ud}=\Gamma_0\,|C(\mu)|^2 H(\mu),
 \label{eq:factor}
\end{equation}
where $H(\mu)$ is the perturbative low-energy factor.
The overall factor $\Gamma_0$ takes the form
\begin{equation}
 \Gamma_0=\frac{G_F^2 |V_{ud}|^2 N_c m_\tau^5}{192\pi^3},
 \label{eq:born}
\end{equation}
where $N_c=3$ is the number of colors and $m_\tau$ is the $\tau$ pole mass.
At tree level, $C(\mu)=H(\mu)=1$, so that $\Gamma_0$ is the Born decay width.
The main task of this work is to calculate the low-energy factor $H(\mu)$ up to $\mathcal{O}(\alpha\alpha_s)$.
For later convenience, we write its perturbative expansion as
\begin{equation}
 H(\mu)=H^{(0,0)}
 +\frac{C_F\alpha_s}{4\pi}H^{(1,0)}(\mu)
 +\frac{\alpha}{4\pi}H^{(0,1)}(\mu)
 +\frac{C_F\alpha_s}{4\pi}\frac{\alpha}{4\pi}H^{(1,1)}(\mu)
 +\cdots,
\end{equation}
where $C_F=(N_c^2-1)/(2N_c)=4/3$.

\begin{figure}[t]
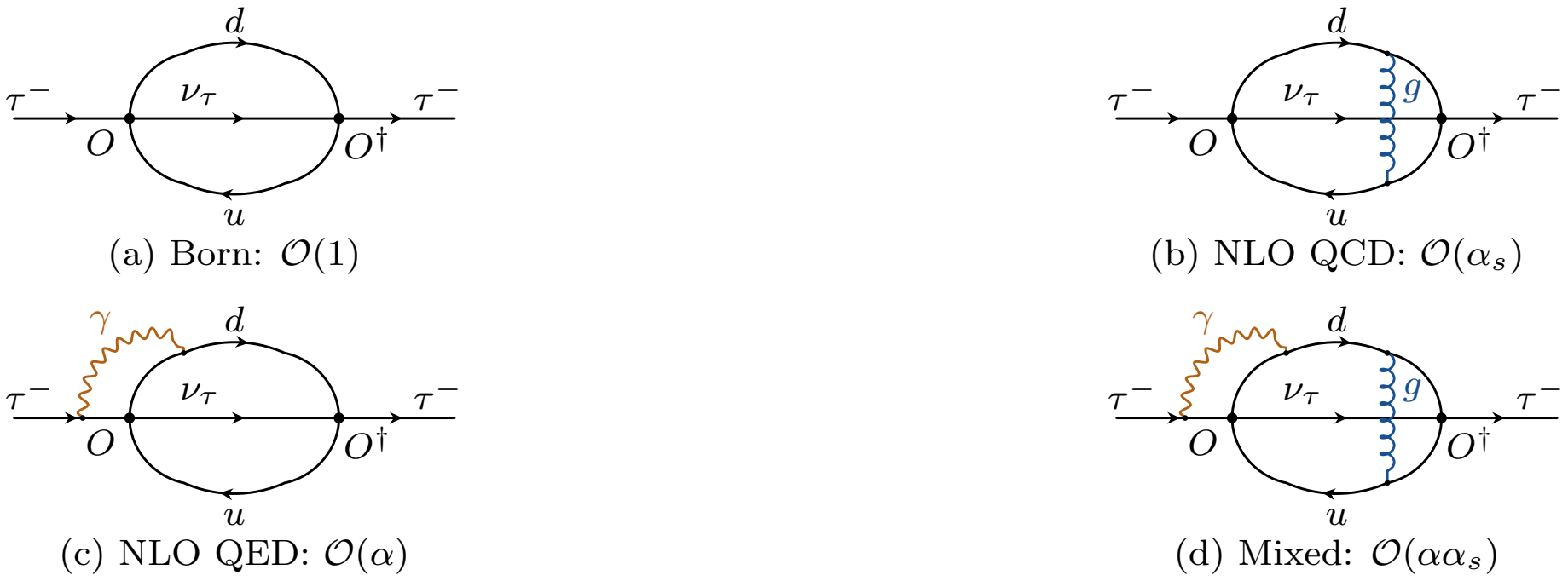

 \centering
 \begin{minipage}{0.48\columnwidth}
  \centering
  \ForwardTauPanel{(a) Born: $\mathcal{O}(1)$}{0}{0}
 \end{minipage}\hfill
 \begin{minipage}{0.48\columnwidth}
  \centering
 \ForwardTauPanel{(b) NLO QCD: $\mathcal{O}(\alpha_s)$}{0}{1}
 \end{minipage}
 \par\vspace{0.5mm}
 \begin{minipage}{0.48\columnwidth}
  \centering
 \ForwardTauPanel{(c) NLO QED: $\mathcal{O}(\alpha)$}{1}{0}
 \end{minipage}\hfill
 \begin{minipage}{0.48\columnwidth}
  \centering
  \ForwardTauPanel{(d) Mixed: $\mathcal{O}(\alpha\alpha_s)$}{1}{1}
 \end{minipage}
 \caption{Representative Feynman diagrams for the $\tau\to\tau$ forward amplitude.
Panel~(a) shows the Born contribution, panels~(b) and~(c) the $\mathcal{O}(\alpha_s)$ and $\mathcal{O}(\alpha)$ corrections, and panel~(d) the mixed $\mathcal{O}(\alpha\alpha_s)$ correction.}
 \label{fig:forward}
\end{figure}

Using the optical theorem, we obtain
\begin{equation}
 H(\mu)=\frac{1}{m_\tau\Gamma_0|C(\mu)|^2} \operatorname{Im}\mathcal M_{\rm fwd},
 \label{eq:optical}
\end{equation}
where $\mathcal M_{\rm fwd}$ is the spin-averaged on-shell forward $\tau\to\tau$ amplitude with two insertions of the effective Hamiltonian.
Representative Feynman diagrams for the forward amplitude are shown in Fig.~\ref{fig:forward}.
The Born width corresponds to a two-loop self-energy diagram, while the $\mathcal{O}(\alpha_s)$ and $\mathcal{O}(\alpha)$ corrections require three-loop diagrams.
At $\mathcal{O}(\alpha\alpha_s)$, the calculation involves four-loop diagrams, whose cuts account for the double-virtual, real-virtual, and double-real contributions.

We generate Feynman diagrams using QGRAF~\cite{Nogueira:1991ex}.
The Dirac and color algebra is performed using FeynCalc~\cite{Shtabovenko:2023idz,Shtabovenko:2025lxq}.
We employ dimensional regularization with $D=4-2\epsilon$ to regulate both ultraviolet and infrared divergences.
For the treatment of $\gamma_5$ in $D$ dimensions, we adopt the BMHV prescription.
The resulting scalar loop integrals are reduced to master integrals using integration-by-parts (IBP) identities implemented in Kira~\cite{Lange:2025fba}.
Counting master integrals related by changes of loop momenta only once, we obtain a total of 29 master integrals.
We evaluate them numerically to a nominal precision of 80 digits using the auxiliary mass flow method implemented in AMFlow~\cite{Liu:2022chg,Huang:2026rjb}, and cross-check the results using analytical and numerical methods.
The definitions, numerical results, and details of the cross-checks are provided in Appendix~\ref{app:integrals}.

Although individual four-loop diagrams contain double and higher poles in $\epsilon$, only single poles survive in the sum over all diagrams.
Using the PSLQ algorithm~\cite{Bailey:1999nv}, we reconstruct the analytic results from the high-precision numerical calculations and obtain
\begin{align}
&H_{\rm bare}^{(0,0)}=1+\epsilon\left(\frac{117}{20}+2\ln\frac{\mu^2}{m_\tau^2}\right)+\mathcal{O}(\epsilon^2),\nonumber \\
&H_{\rm bare}^{(1,0)}= \frac{11}{5} +\epsilon\left( \frac{2302}{75}+\frac{33}{5}\ln\frac{\mu^2}{m_\tau^2}-24\zeta_3 \right)+\mathcal O(\epsilon^2),\nonumber \\
&H_{\rm bare}^{(0,1)}=\frac{7}{\epsilon}+\frac{12773}{180} -2\pi^2+21\ln\frac{\mu^2}{m_\tau^2}+\mathcal O(\epsilon), \nonumber\\
 &H_{\rm bare}^{(1,1)}= \frac{1649}{30\epsilon} +\frac{75546689}{81000} -\frac{872}{135}\pi^2 -168\zeta_3+\frac{3298}{15}\ln\frac{\mu^2}{m_\tau^2}  +\mathcal O(\epsilon).
 \label{eq:baretotal}
\end{align}
Here we retain the $\mathcal{O}(\epsilon)$ terms in $H_{\rm bare}^{(0,0)}$ and $H_{\rm bare}^{(1,0)}$, as they are needed in the subsequent renormalization.

We perform the renormalization in two steps: in this section we consider the standard QCD and QED renormalization, leaving the renormalization of the four-fermion operator to the next section.
Since the Born amplitude is independent of $\alpha$ and $\alpha_s$, coupling-constant counterterms contribute only beyond the perturbative accuracy considered here.
The Born and pure QCD diagrams contain no internal $\tau$ propagators, and hence no $\tau$-mass counterterm contributes at the orders considered.
The only standard counterterm contribution comes from the on-shell field renormalization of the external $\tau$, introduced by the LSZ reduction formula as $Z_{2,\tau}^{\rm OS}$.
The standard counterterm contributions are thus given by
\begin{equation} 
H_{\rm CT}^{(1,0)}=0,\qquad H_{\rm CT}^{(0,1)}=\delta Z_{2,\tau}^{\rm OS}H_{\rm bare}^{(0,0)},\qquad H_{\rm CT}^{(1,1)}=\delta Z_{2,\tau}^{\rm OS}H_{\rm bare}^{(1,0)}, 
\label{eq:cctterm}
\end{equation}
with 
\begin{equation}
 \delta Z_{2,\tau}^{\rm OS} =-\frac{3}{\epsilon}-4 -3\ln\frac{\mu^2}{m_\tau^2} +\mathcal{O}(\epsilon).
 \label{eq:tauOS}
\end{equation}
Here $\delta Z_{2,\tau}^{\rm OS}$ denotes the one-loop on-shell field-renormalization constant of the $\tau$ lepton, with the factor $\alpha/(4\pi)$ stripped off.

Adding the standard counterterms in Eq.~\eqref{eq:cctterm} to the bare results in Eq.~\eqref{eq:baretotal}, we obtain
\begin{align}
 &H_{\rm std}^{(0,0)}=H_{\rm bare}^{(0,0)},\qquad H_{\rm std}^{(1,0)}=H_{\rm bare}^{(1,0)},\nonumber\\
 &H_{\rm std}^{(0,1)} =\frac{4}{\epsilon}+\frac{4447}{90} -2\pi^2+12\ln\frac{\mu^2}{m_\tau^2} +\mathcal O(\epsilon),\nonumber\\
 &H_{\rm std}^{(1,1)} =\frac{1451}{30\epsilon} +\frac{67375409}{81000} -\frac{872}{135}\pi^2-96\zeta_3 +\frac{2902}{15}\ln\frac{\mu^2}{m_\tau^2} +\mathcal O(\epsilon).
 \label{eq:convtotal}
\end{align}
The remaining single poles are canceled by the renormalization of the four-fermion operator, which we perform in the next section.

\section{Operator renormalization and scheme conversion}
\label{sec:renormalization}
We adopt the four-fermion operator-renormalization convention used for the Wilson coefficient of Ref.~\cite{Moretti:2025ghw}.
This convention specifies $\overline{\mathrm{MS}}$ subtraction, the naive dimensional regularization (NDR) prescription for $\gamma_5$, and the evanescent-operator definition given below.
We implement this convention in the BMHV calculation by constructing local counterterm vertices.

For convenience, we introduce the notation
\begin{equation}
 O_{ij}=\gamma^\mu P_i\otimes\gamma_\mu P_j,
\end{equation}
where $i,j\in\{L,R\}$ and $P_{L,R}=(1\mp\gamma_5)/2$ are the chiral projectors.
The first and second Dirac chains correspond to the leptonic and quark currents, respectively.
The Dirac structure of the four-fermion operator in Eq.~\eqref{eq:heff} is thus $O_{LL}$.
Including the operator counterterms, the effective vertex reads
\begin{equation}
 \mathcal V=O_{LL} +\frac{C_F\alpha_s}{4\pi}K^{(1,0)} +\frac{\alpha}{4\pi}K^{(0,1)} +\frac{C_F\alpha_s}{4\pi}\frac{\alpha}{4\pi}K^{(1,1)} +\cdots,
 \label{eq:effvertex}
\end{equation}
where $K^{(i,j)}$ are local Dirac tensors accounting for both operator renormalization and scheme conversion.

To determine the counterterm vertices in Eq.~\eqref{eq:effvertex}, we calculate the amputated four-point Green functions with all fermion masses neglected and the charged external fermions taken off shell.
We denote by $G_X[T]$ the Green function evaluated perturbatively in QCD and QED using the $\gamma_5$ prescription $X$, with $T$ specifying the Dirac structure of the four-fermion vertex.
In the BMHV calculation with the effective vertex $\mathcal V$, we perform only the standard QCD and QED renormalization, whereas in the NDR calculation with the original vertex $O_{LL}$, we also include the operator renormalization.
The counterterm vertices are then determined order by order through the matching condition
\begin{equation}
 G_{\rm BMHV}^{\rm std}[\mathcal V] =G_{\rm NDR}^{\rm ren}[O_{LL}].
 \label{eq:schemematching}
\end{equation}

On the NDR side of the matching, we use the evanescent-operator definition of Ref.~\cite{Moretti:2025ghw},
\begin{equation}
 E=\gamma^\mu\gamma^\nu\gamma^\rho P_L \otimes\gamma_\mu\gamma_\nu\gamma_\rho P_L -(16-4\epsilon)O_{LL}.
 \label{eq:evanescent}
\end{equation}
The renormalized Green function is then given by
\begin{equation}
 G_{\rm NDR}^{\rm ren}[O_{LL}] =\mathcal Z_{OO}G_{\rm NDR}^{\rm std}[O_{LL}] +\mathcal Z_{OE}G_{\rm NDR}^{\rm std}[E],
 \label{eq:ndrgreen}
\end{equation}
where the required operator-renormalization constants are given by~\cite{Moretti:2025ghw} (see also Ref.~\cite{Gorbahn:2022rgl}):
\begin{align}
 \mathcal Z_{OO}={}& 1-\frac{\alpha}{4\pi}\frac{2}{\epsilon} +\frac{C_F\alpha_s}{4\pi}\frac{\alpha}{4\pi} \frac{7}{4\epsilon}+\cdots,\nonumber\\
 \mathcal Z_{OE}={}& -\frac{\alpha}{4\pi}\frac{1}{12\epsilon} +\frac{C_F\alpha_s}{4\pi}\frac{\alpha}{4\pi} \frac{7}{24\epsilon}+\cdots.
 \label{eq:ndrZentries}
\end{align}

Applying the matching condition in Eq.~\eqref{eq:schemematching} order by order, we obtain the counterterm vertices
\begin{align}
 K^{(1,0)}={}&-\frac{E_H}{4\epsilon},\qquad K^{(0,1)}=\frac{1}{\epsilon} \left(-2O_{LL}-\frac{E_A}{6} +\frac{E_B}{12}+\frac{E_H}{18}\right),\nonumber\\
 K^{(1,1)}={}&K_{\rm pole}^{(1,1)} -\frac{37}{18}O_{LL} +\frac{23}{9}O_{LR}
 -O_{RL} +\frac{5}{3}O_{RR}.
 \label{eq:countertermvertices}
\end{align}
The explicit expressions for $E_A$, $E_B$, $E_H$, and $K_{\rm pole}^{(1,1)}$, together with details of the matching calculation, are given in Appendix~\ref{app:evanescent}.

Replacing $O_{LL}$ by the effective vertex $\mathcal V$ in the calculation of the standard-renormalized forward amplitude and expanding order by order, we obtain the operator-counterterm contributions to the low-energy factor,
\begin{align}
 H_{\rm op}^{(1,0)}={}& \frac{4}{5}+\mathcal O(\epsilon),\qquad H_{\rm op}^{(0,1)}= -\frac{4}{\epsilon}-\frac{1256}{45} -8\ln\frac{\mu^2}{m_\tau^2} +\mathcal O(\epsilon),\nonumber\\
 H_{\rm op}^{(1,1)}={}& -\frac{1451}{30\epsilon} -\frac{62960909}{81000} +\frac{62}{135}\pi^2+96\zeta_3 -\frac{2767}{15}\ln\frac{\mu^2}{m_\tau^2} +\mathcal O(\epsilon).
 \label{eq:opct}
\end{align}
Adding these contributions to Eq.~\eqref{eq:convtotal}, we find that all remaining poles cancel and obtain the renormalized low-energy factor:
\begin{align}
 H_{\rm ren}^{(0,0)}={}&1,\qquad  H_{\rm ren}^{(1,0)}=3,\qquad H_{\rm ren}^{(0,1)}= \frac{43}{2}-2\pi^2+4\ln\frac{\mu^2}{m_\tau^2},
 \nonumber\\
 H_{\rm ren}^{(1,1)}={}& \frac{109}{2}-6\pi^2+9\ln\frac{\mu^2}{m_\tau^2}.
 \label{eq:hndr}
\end{align}
Here, $H_{\rm ren}$ is defined in the same operator-renormalization convention as the Wilson coefficient in Ref.~\cite{Moretti:2025ghw}, including the evanescent-operator definition in Eq.~\eqref{eq:evanescent}.

\section{Decay width and numerical results}
\label{sec:results}
We now combine the renormalized low-energy factor $H_{\rm ren}$ with the Wilson coefficient reported in Ref.~\cite{Moretti:2025ghw}.
In that reference, the Wilson coefficient is related to the renormalization-group-invariant coefficient $\hat C$ by
\begin{equation}
 C^{(5)}(\mu)=J_5(\mu)u_5(\mu)\hat C,
\end{equation}
where the superscript $(5)$ denotes the number of active quark flavors.
The product $u_5(\mu)\hat C$ is given in Eq.~(20) of Ref.~\cite{Moretti:2025ghw}, while $J_5(\mu)$ can be determined from the evolution equation
\begin{equation}
 \frac{d C^{(5)}(\mu)}{d\ln\mu} =\gamma^{(5)}(\mu)C^{(5)}(\mu),
 \label{eq:rge}
\end{equation}
with $\gamma^{(5)}(\mu)$ and $u_5(\mu)$ given in
Eqs.~(15) and (17) of that reference, respectively.\footnote{For our evanescent-operator convention, we set $a=1$ in the anomalous dimension.}
Using the two-loop QED and QCD beta functions, we obtain
\begin{equation}
 J_5(\mu)=1+\frac{\alpha^{(5)}(\mu)}{4\pi}\frac{61}{600} +\frac{\alpha^{(5)}(\mu)\alpha_s^{(5)}(\mu)}{(4\pi)^2}\frac{14759}{9522} +\cdots.
\end{equation}
Combining these results and expanding to the orders considered here, we obtain the fixed-order Wilson coefficient
\begin{align}
 C^{(5)}(\mu)=1 &+\frac{\alpha^{(5)}(\mu)}{4\pi} \left(-2\ln\frac{\mu^2}{M_Z^2}-\frac{11}{3}\right) \nonumber\\
 &+\frac{\alpha^{(5)}(\mu)\alpha_s^{(5)}(\mu)}{(4\pi)^2} \left( 2\ln\frac{\mu^2}{M_Z^2} +\frac{95}{18} -\frac{4}{s_W^2} -\frac{2c_W^2}{s_W^4}\ln\frac{M_W^2}{M_Z^2} \right)+\cdots,
 \label{eq:wilson}
\end{align}
where $c_W^2=M_W^2/M_Z^2$ and $s_W^2=1-c_W^2$.
At the orders considered here, the three- and four-flavor Wilson coefficients are obtained from Eq.~\eqref{eq:wilson} by simply replacing the five-flavor couplings with their respective counterparts.\footnote{Up to $\mathcal O(\alpha\alpha_s)$, no closed heavy-quark loops contribute to the matching of the four-fermion operator across the heavy-quark thresholds.
Hence, the functional form of the Wilson coefficient is independent of the number of active quark flavors at the orders considered here.
In addition, the flavor-number dependence of the couplings enters the Wilson coefficient only at higher orders.}

Substituting Eqs.~\eqref{eq:hndr} and \eqref{eq:wilson} into Eq.~\eqref{eq:factor} and expanding in $\alpha$ and $\alpha_s$, we obtain the fixed-order result for the inclusive nonstrange decay width
\begin{align}
 \Gamma_{ud}^{\rm fixed} =&\Gamma_0\bigg[1+\frac{\alpha_s}{\pi} +\frac{\alpha}{\pi} \left( \ln\frac{M_Z^2}{m_\tau^2} +\frac{85}{24}-\frac{\pi^2}{2} \right) \nonumber\\
 &+\frac{\alpha\alpha_s}{\pi^2} \left( \frac34\ln\frac{M_Z^2}{m_\tau^2} +\frac{485}{144}-\frac{\pi^2}{2} -\frac{1}{2s_W^2} -\frac{c_W^2}{4s_W^4}\ln\frac{M_W^2}{M_Z^2} \right)\bigg].
 \label{eq:smwidth}
\end{align}
As expected, the explicit dependence on the scale $\mu$ cancels between the low-energy factor and the Wilson coefficient at the orders considered here.
The $\mathcal O(\alpha)$ contribution reproduces the result of Ref.~\cite{Braaten:1990ef}, while the $\ln(M_Z^2/m_\tau^2)$ term at $\mathcal O(\alpha\alpha_s)$ agrees with that obtained by combining the known short-distance electroweak logarithms~\cite{Sirlin:1981ie,Erler:2002mv} with the one-loop QCD correction.

For phenomenological applications, we extend the decay-width expression given in Eq.~(10.44) of the Review of Particle Physics~\cite{ParticleDataGroup:2024cfk} to include our mixed correction.
Retaining the QCD corrections through $\mathcal O(\alpha_s^4)$, we obtain:\footnote{The leading finite-$W$-mass correction is included multiplicatively.}
\begin{align}
 \Gamma_{ud}={}&\Gamma_0 S(m_\tau,M_Z) \left(1+\frac35\frac{m_\tau^2-m_\mu^2}{M_W^2}\right) \bigg[ 1+\frac{\alpha_s}{\pi} +5.202\left(\frac{\alpha_s}{\pi}\right)^2 \nonumber\\
 &+26.37\left(\frac{\alpha_s}{\pi}\right)^3 +127.1\left(\frac{\alpha_s}{\pi}\right)^4 +\frac{\alpha}{\pi} \left(\frac{85}{24}-\frac{\pi^2}{2}\right) \nonumber\\
 &+\frac{\alpha\alpha_s}{\pi^2} \left( \frac{485}{144}-\frac{\pi^2}{2} -\frac{1}{2s_W^2} -\frac{c_W^2}{4s_W^4}\ln\frac{M_W^2}{M_Z^2} \right) +\delta_{\rm NP} \bigg],
 \label{eq:pdgwidth}
\end{align}
where $S(m_\tau,M_Z)$ is the short-distance electroweak correction factor with large logarithms resummed~\cite{Marciano:1988vm,Erler:2002mv}, and $\delta_{\rm NP}$ accounts for nonperturbative and quark-mass-suppressed contributions.
The $\ln(M_Z^2/m_\tau^2)$ term at $\mathcal O(\alpha\alpha_s)$ in Eq.~\eqref{eq:smwidth} is not included explicitly, since it is already generated by the product of $S(m_\tau,M_Z)$ and $(1+\alpha_s/\pi)$.

To evaluate Eq.~\eqref{eq:pdgwidth} numerically, we adopt the
following input parameters based on Ref.~\cite{ParticleDataGroup:2024cfk}:
\begin{align*}
&m_\tau=1.77693~\mathrm{GeV},\quad
 m_\mu=0.1056584~\mathrm{GeV},\quad
 M_W=80.3692~\mathrm{GeV},\\
&M_Z=91.1876~\mathrm{GeV},\quad
 G_F=1.1663788\times10^{-5}~\mathrm{GeV}^{-2},\quad
 |V_{ud}|=0.97367,\\
&\alpha(m_\tau)=1/133.450,\quad
 \alpha_s^{(3)}(m_\tau)=0.314,\quad
 S(m_\tau,M_Z)=1.01908,\quad
 \delta_{\rm NP}=0.0141.
\end{align*}
Here, both coupling constants are defined in the $\overline{\mathrm{MS}}$ scheme.

With these inputs, the individual contributions in the square brackets of Eq.~\eqref{eq:pdgwidth} are presented in Table~\ref{tab:corrections}.
The new mixed correction decreases the decay width by approximately $0.056\%$ relative to the prediction without this contribution, leading to an inclusive decay width of $\Gamma_{ud}=1.4097\times10^{-12}~\mathrm{GeV}$.
Using the recent prediction for the inclusive electronic decay width $\Gamma_e=4.0324\times10^{-13}~\mathrm{GeV}$~\cite{Hoferichter:2026udt}, we obtain the ratio $R_{ud}=\Gamma_{ud}/\Gamma_e=3.4958$.

\begin{table*}[t]
 \centering
 \caption{Numerical values of the individual correction terms in the square brackets of Eq.~\eqref{eq:pdgwidth}, expressed in percent.}
 \label{tab:corrections}
 \setlength{\tabcolsep}{3pt}
 \begin{tabular}{|C{2cm}*{7}{|C{1.7cm}}|}
  \hline
 Term
  & $\mathcal O(\alpha_s)$
  & $\mathcal O(\alpha_s^2)$
  & $\mathcal O(\alpha_s^3)$
  & $\mathcal O(\alpha_s^4)$
  & $\mathcal O(\alpha)$
  & $\mathcal O(\alpha\alpha_s)$
  & $\delta_{\rm NP}$ \\
  \hline
  Value (\%)
  & 9.9949 & 5.1967 & 2.6330 & 1.2684
  & -0.3323 & -0.0673 & 1.4100 \\
  \hline
 \end{tabular}
\end{table*}

\section{Conclusions}
\label{sec:conclusion}
We calculate the mixed $\mathcal O(\alpha\alpha_s)$ correction to the inclusive nonstrange hadronic decay width of the $\tau$ lepton in the massless-quark limit.
We evaluate the four-loop forward amplitude in the low-energy effective theory using the BMHV prescription for $\gamma_5$.
We construct local counterterm vertices to renormalize the four-fermion operator in the convention used for the known Wilson coefficient.
Combining the resulting low-energy factor with this coefficient, we obtain the complete mixed correction at leading power in $m_\tau^2/M_W^2$.

We incorporate our result into the phenomenological expression given in the Review of Particle Physics, which includes higher-order QCD corrections and resummed short-distance electroweak logarithms.
The added mixed term reduces the predicted width by approximately $0.056\%$, yielding $\Gamma_{ud}=1.4097\times10^{-12}~\mathrm{GeV}$.

\appendix
\section{Numerical values of the master integrals}
\label{app:integrals}
In this appendix, we present the numerical results for the master integrals entering the four-loop forward $\tau\to\tau$ amplitude.
We denote the external $\tau$ momentum by $p$ and the four loop momenta by $k_1$, $k_2$, $k_3$, and $k_4$, respectively.
We make the integrals dimensionless by expressing all momenta and masses in units of $m_\tau$, so that $p^2=1$.
The overall power of $m_\tau$ can be restored by dimensional analysis.

The inverse propagators used to construct the master integrals go as follows:
\begin{align}
 &D_1=k_4^2,\qquad D_2=k_3^2,\qquad D_3=k_2^2,\qquad D_4=k_1^2,\qquad D_5=(k_3+k_4)^2,\nonumber\\
 & D_6=(k_1+k_2)^2,\qquad D_7=(k_2-k_4)^2,\qquad D_8=(k_1-k_3)^2,\nonumber\\
 &D_9=(k_1+k_2-k_3-k_4-p)^2,\qquad D_{10}=(k_2+k_3)^2,\qquad D_{11}=(k_1-p)^2-1,\nonumber \\
 &D_{12}=(k_1-k_3-k_4-p)^2,\qquad  D_{13}=(k_3-k_4)^2,\qquad  D_{14}=(k_2-k_3)^2,\nonumber\\
 &D_{15}=(k_2-k_4+p)^2,\qquad D_{16}=(k_2+k_3-p)^2,\qquad D_{17}=(k_1-k_2)^2,\nonumber\\
 &D_{18}=(k_2-k_3+k_4+p)^2,\qquad D_{19}=(k_1+p)^2-1,\qquad D_{20}=(k_1-k_2+k_4+p)^2,\nonumber\\
 &D_{21}=(k_1+k_2+k_4)^2,\qquad D_{22}=(k_1-k_3+k_4+p)^2,\qquad  D_{23}=(k_1-k_2+k_3)^2,\nonumber \\
 &D_{24}=(k_2-k_3-k_4+p)^2.\nonumber
 \label{eq:denominators}
\end{align}
With the notation
\begin{equation}
 I_{\{a_1,\ldots,a_N\}}= \int\prod_{\ell=1}^{4}\frac{\mathrm d^D k_\ell}{i\pi^{D/2}} \prod_{j=1}^{N}(D_{|a_j|}+i0)^{-\operatorname{sgn}(a_j)},\nonumber
 \label{eq:idef}
\end{equation}
The 29 master integrals are given by
{\allowdisplaybreaks[2]
\begin{align*}
& M_{1}=I_{\{1,2,3,4,5,6,7,8,9\}}, \qquad M_{2}=I_{\{1,2,7,10,11,12\}},\qquad M_{3}=I_{\{1,4,6,13,14,15\}}, \\
& M_{4}=I_{\{2,3,5,6,7,8,16\}},\qquad M_{5}=I_{\{1,13,14,17,19\}}, \qquad M_{6}=I_{\{1,2,17,18,19\}},\\
 &M_{7}=I_{\{1,3,13,14,18,19\}}, \qquad M_{8}=I_{\{1,2,3,17,18,19\}},\qquad M_{9}=I_{\{1,2,-3,14,17,18,19\}}, \\
& M_{10}=I_{\{1,3,14,17,18,19\}},\qquad M_{11}=I_{\{1,13,14,17,18,19\}}, \qquad M_{12}=I_{\{1,-3,13,14,17,18,19\}},\\
& M_{13}=I_{\{-1,2,13,14,17,18,19\}},\qquad M_{14}=I_{\{1,3,13,14,17,18,19\}},\qquad M_{15}=I_{\{1,2,4,13,14,17,18,19\}}, \\
& M_{16}=I_{\{3,13,14,17,19,20\}},\qquad M_{17}=I_{\{2,13,17,19,20\}},\qquad M_{18}=I_{\{1,-3,13,14,17,19,20\}},\\
& M_{19}=I_{\{1,3,13,14,17,19,20\}}, \qquad M_{20}=I_{\{1,2,-3,14,17,19,20\}},\qquad M_{21}=I_{\{1,3,4,10,22\}}, \\
& M_{22}=I_{\{1,3,4,8,10,21,22\}},\qquad M_{23}=I_{\{1,2,4,6,10,22\}}, \qquad M_{24}=I_{\{1,3,14,17,19,23,24\}},\\
& M_{25}=I_{\{1,2,-4,14,17,19,24\}}, \qquad M_{26}=I_{\{1,2,14,17,19,24\}},\qquad M_{27}=I_{\{1,2,3,-4,19,23,24\}}, \\
& M_{28}=I_{\{1,2,3,-14,19,23,24\}},\qquad M_{29}=I_{\{1,2,3,19,23,24\}}.
\end{align*}}

The master integrals are evaluated using AMFlow~\cite{Liu:2022chg,Huang:2026rjb} with a nominal precision of 80 digits. 
Since only their imaginary parts contribute to the decay width, we present them below:
{\allowdisplaybreaks[2] 
\begin{align*}
&\operatorname{Im}M_{2}=0,\qquad  \operatorname{Im}M_{5}=0,\qquad \operatorname{Im}M_{6}=0,\\
 &\operatorname{Im}M_{1}=-65.152092 - 252.9048\epsilon + 439.75545\epsilon^{2} + 5632.19\epsilon^{3} + 19710.179\epsilon^{4},\\
 &\operatorname{Im}M_{3}=\tfrac{0.39269908}{\epsilon} + 4.8528983 + 27.052151\epsilon + 87.41839\epsilon^{2} + 157.14113\epsilon^{3} + 2.4478284\epsilon^{4},\\
 &\operatorname{Im}M_{4}=-\tfrac{4.712389}{\epsilon^{2}} - \tfrac{52.736992}{\epsilon} - 257.47063 - 715.55452\epsilon - 1164.7537\epsilon^{2} - 733.45136\epsilon^{3}\\
 &\qquad\qquad+ 1547.6093\epsilon^{4},\\
 &\operatorname{Im}M_{7}=-\tfrac{3.1415927}{\epsilon^{2}} - \tfrac{27.304013}{\epsilon} - 112.52743 - 295.59911\epsilon - 553.67341\epsilon^{2} - 774.93017\epsilon^{3}\\
 &\qquad\qquad - 807.38377\epsilon^{4},\\
 &\operatorname{Im}M_{8}=\tfrac{0.26179939}{\epsilon} + 2.8425664 + 15.6557\epsilon + 58.352847\epsilon^{2} + 165.9387\epsilon^{3} + 385.3776\epsilon^{4},\\
 &\operatorname{Im}M_{9}=-\tfrac{0.26179939}{\epsilon^{2}} - \tfrac{1.729919}{\epsilon} - 7.4452934 - 23.892241\epsilon - 65.784928\epsilon^{2} - 160.29829\epsilon^{3}\\
 &\qquad\qquad - 365.71711\epsilon^{4},\\
 &\operatorname{Im}M_{10}=-\tfrac{0.78539816}{\epsilon^{2}} - \tfrac{5.255207}{\epsilon} - 23.275793 - 77.504973\epsilon - 222.6477\epsilon^{2} - 567.7206\epsilon^{3}\\
 &\qquad\qquad - 1353.2576\epsilon^{4},\\
 &\operatorname{Im}M_{11}=-\tfrac{0.78539816}{\epsilon^{2}} - \tfrac{5.6479061}{\epsilon} - 25.675734 - 87.096867\epsilon - 250.55807\epsilon^{2} - 636.48801\epsilon^{3}\\
 &\qquad\qquad - 1498.6817\epsilon^{4},\\
 &\operatorname{Im}M_{12}=-\tfrac{0.52359878}{\epsilon^{2}} - \tfrac{3.634371}{\epsilon} - 16.110389- 53.281905\epsilon - 150.13123\epsilon^{2} - 374.11192\epsilon^{3} \\
 &\qquad\qquad- 867.93307\epsilon^{4},\\
 &\operatorname{Im}M_{13}=\tfrac{0.043633231}{\epsilon} + 0.46285277 + 2.4814896\epsilon+ 8.9627382\epsilon^{2} + 24.560131\epsilon^{3} + 54.587666\epsilon^{4},\\
 &\operatorname{Im}M_{14}=-\tfrac{2.3561945}{\epsilon^{2}} - \tfrac{23.556978}{\epsilon} - 102.11529 - 280.2869\epsilon - 544.03469\epsilon^{2} - 798.40219\epsilon^{3}\\
 &\qquad\qquad - 880.72089\epsilon^{4},\\
 &\operatorname{Im}M_{15}=34.002187 + 301.58417\epsilon + 1385.0467\epsilon^{2}+ 4227.5773\epsilon^{3} + 9597.275\epsilon^{4},\\
 &\operatorname{Im}M_{16}=0.034137488 + 0.53111846\epsilon + 4.1051815\epsilon^{2}+ 21.026562\epsilon^{3} + 80.342528\epsilon^{4},\\
 &\operatorname{Im}M_{17}=\tfrac{0.26179939}{\epsilon} + 2.7553 + 14.646835\epsilon+ 52.417286\epsilon^{2} + 142.21518\epsilon^{3} + 312.73305\epsilon^{4},\\
 &\operatorname{Im}M_{18}=-\tfrac{1.0471976}{\epsilon^{2}} - \tfrac{7.3996417}{\epsilon} - 33.227545 - 111.34648\epsilon - 317.16994\epsilon^{2} - 798.43726\epsilon^{3}\\
 &\qquad\qquad - 1867.0542\epsilon^{4},\\
 &\operatorname{Im}M_{19}=-\tfrac{0.78539816}{\epsilon^{2}} - \tfrac{5.9779804}{\epsilon} - 28.255645 - 98.107613\epsilon - 278.43631\epsilon^{2} - 663.45974\epsilon^{3}\\
 &\qquad\qquad - 1368.6555\epsilon^{4},\\
 &\operatorname{Im}M_{20}=-\tfrac{1.0471976}{\epsilon^{2}} - \tfrac{7.1160257}{\epsilon} - 31.3802 - 103.49015\epsilon - 292.26942\epsilon^{2} - 730.5776\epsilon^{3}\\
 &\qquad\qquad - 1703.2464\epsilon^{4},\\
 &\operatorname{Im}M_{21}=-0.021816616 - 0.33687336\epsilon - 2.5806782\epsilon^{2}- 13.078085\epsilon^{3} - 49.332399\epsilon^{4},\\
 &\operatorname{Im}M_{22}=-\tfrac{1.5707963}{\epsilon^{2}} - \tfrac{19.149794}{\epsilon} - 104.97334 - 357.35975\epsilon - 842.26689\epsilon^{2} - 1413.1279\epsilon^{3}\\
 &\qquad\qquad - 1554.4195\epsilon^{4},\\
 &\operatorname{Im}M_{23}=\tfrac{0.52359878}{\epsilon} + 7.2559292 + 48.655124\epsilon+ 210.95169\epsilon^{2} + 665.83602\epsilon^{3} + 1632.2027\epsilon^{4},\\
 &\operatorname{Im}M_{24}=-\tfrac{0.78539816}{\epsilon^{2}} - \tfrac{5.9779804}{\epsilon} - 29.40985 - 108.33258\epsilon - 332.44572\epsilon^{2} - 872.83932\epsilon^{3}\\
 &\qquad\qquad - 2034.0321\epsilon^{4},\\
 &\operatorname{Im}M_{25}=-\tfrac{1.5707963}{\epsilon^{2}} - \tfrac{10.575864}{\epsilon} - 46.270787 - 151.27463\epsilon - 423.83928\epsilon^{2} - 1051.1742\epsilon^{3}\\
 &\qquad\qquad - 2434.6807\epsilon^{4},\\
 &\operatorname{Im}M_{26}=-\tfrac{0.78539816}{\epsilon^{2}} - \tfrac{5.5170064}{\epsilon} - 24.906124- 84.13838\epsilon - 242.36133\epsilon^{2} - 617.29763\epsilon^{3}\\
 &\qquad\qquad - 1460.4952\epsilon^{4},\\
 &\operatorname{Im}M_{27}=\tfrac{0.39269908}{\epsilon} + 4.0963796 + 21.563212\epsilon + 76.333802\epsilon^{2} + 204.61739\epsilon^{3} + 443.9906\epsilon^{4},\\
 &\operatorname{Im}M_{28}=\tfrac{0.043633231}{\epsilon} + 0.46157094 + 2.466316\epsilon + 8.8716887\epsilon^{2} + 24.190888\epsilon^{3} + 53.448213\epsilon^{4},\\
 &\operatorname{Im}M_{29}=\tfrac{0.26179939}{\epsilon} + 2.7799417 + 14.924427\epsilon+ 54.00389\epsilon^{2} + 148.35337\epsilon^{3} + 330.84926\epsilon^{4}.
\end{align*}
}

We cross-check the master integrals using analytical and numerical methods.
We evaluate $M_1$ using the known result for a three-loop massless propagator integral~\cite{Panzer:2013cha}, and $M_2,M_3,M_4,M_5,M_6,M_7,M_{10},M_{17},M_{21},M_{23}$ using successive integrations in terms of gamma and beta functions.
These results agree with the AMFlow results to 65 digits.
For $M_8,M_9,M_{11},M_{12},M_{13},M_{16},M_{18},M_{20},M_{22},M_{25},M_{26},M_{27},M_{28},M_{29}$, we obtain agreement to at least 40 digits using generalized hypergeometric representations derived from successive loop integrations and Mellin--Barnes representations.
The remaining four integrals are checked using pySecDec~\cite{Borowka:2017idc,Heinrich:2023til}, with agreement to five or six digits through $\epsilon^0$ for $M_{14},M_{15},M_{19}$ and through $\epsilon^1$ for $M_{24}$.

\section{Details of the operator renormalization and scheme conversion}
\label{app:evanescent}
In this appendix, we describe the determination of the counterterm vertices in Eq.~\eqref{eq:countertermvertices} and give their explicit Dirac structures.
We consider the four-point Green function for $\tau^-(p_1)\to\nu_\tau(p_2)+d(p_3)+\bar u(p_4)$, with $p_1=p_2+p_3+p_4$.
We choose the momentum configuration
\begin{equation}
 p_1=p_2=q_1,\quad p_3=-p_4=q_2,\quad \text{with}\quad q_1^2=q_2^2=(q_1-q_2)^2=-Q^2.
 \label{eq:appBkinematics}
\end{equation}
Both $q_1$ and $q_2$ are taken to be four-dimensional, and the calculation is performed in Feynman gauge.
To simplify the tensor reduction, we decompose the loop momenta into components parallel and perpendicular to the plane spanned by $q_1$ and $q_2$.
The resulting scalar integrals are then reduced to master integrals and evaluated using the same methods as in Sec.~\ref{sec:calculation}.
In both prescriptions, we perform the standard renormalization by multiplying the bare amputated Green functions by the product of external-field renormalization factors in the $\overline{\mathrm{MS}}$ scheme
\begin{align}
 F_\psi=\left(Z_{2,\tau}^{\rm\overline{MS}}Z_{2,u}^{\rm\overline{MS}}Z_{2,d}^{\rm\overline{MS}}\right)^{1/2} =1-\frac{\alpha}{4\pi}\frac{7}{9\epsilon} -\frac{C_F\alpha_s}{4\pi}\frac{1}{\epsilon}+\frac{C_F\alpha_s}{4\pi}\frac{\alpha}{4\pi} \left(\frac{7}{9\epsilon^2}+\frac{5}{12\epsilon}\right)+\cdots.
 \label{eq:appBfieldfactor}
\end{align}

To make the matching procedure explicit, we denote by $G_X^{(i,j)}[T]$ the coefficient of $(C_F\alpha_s/4\pi)^i(\alpha/4\pi)^j$ in the standard-renormalized Green function $G_X^{\rm std}[T]$, where $X\in\{\mathrm{BMHV},\mathrm{NDR}\}$, and $G_X^{(0,0)}[T]=T$.
Expanding the matching condition in Eq.~\eqref{eq:schemematching} and using Eqs.~\eqref{eq:effvertex}, \eqref{eq:ndrgreen}, and \eqref{eq:ndrZentries}, we obtain at one loop
\begin{align}
 G_{\rm BMHV}^{(1,0)}[O_{LL}]+K^{(1,0)} &={}G_{\rm NDR}^{(1,0)}[O_{LL}],\\
 G_{\rm BMHV}^{(0,1)}[O_{LL}]+K^{(0,1)} &={}G_{\rm NDR}^{(0,1)}[O_{LL}] -\frac{1}{\epsilon}\left(2O_{LL}+\frac{E}{12}\right),
 \label{eq:appBoneloopmatching}
\end{align}
and at mixed order
\begin{align}
 &G_{\rm BMHV}^{(1,1)}[O_{LL}] +G_{\rm BMHV}^{(1,0)}[K^{(0,1)}] +G_{\rm BMHV}^{(0,1)}[K^{(1,0)}] +K^{(1,1)}\nonumber\\
 &\qquad=G_{\rm NDR}^{(1,1)}[O_{LL}] -\frac{1}{\epsilon}\left(2G_{\rm NDR}^{(1,0)}[O_{LL}] +\frac{1}{12}G_{\rm NDR}^{(1,0)}[E]\right) +\frac{1}{\epsilon}\left(\frac{7}{4}O_{LL}+\frac{7}{24}E\right).
 \label{eq:appBmixedmatching}
\end{align}
The Dirac algebra on each side is performed in the corresponding $\gamma_5$ prescription.
On the NDR side of the matching, we use the NDR anticommutation rules to move each $\gamma_5$ to the right end of its Dirac chain.
We then interpret the resulting tensors in the BMHV prescription for comparison with the tensors on the left-hand side.
The counterterm vertices are determined by requiring ultraviolet finiteness on the BMHV side and agreement of the physical components in the four-dimensional limit.

Following the matching procedure described above, we obtain the counterterm vertices given in Eq.~\eqref{eq:countertermvertices}, with
\begin{align}
 E_A={}&\gamma^\mu P_L\gamma^\nu\gamma^\rho \otimes\gamma_\mu P_L\gamma_\nu\gamma_\rho +(D^2-10D+8)O_{LL},\nonumber\\
 E_B={}&(D-2)^2O_{LL} -\gamma^\mu P_L\gamma^\nu\gamma^\rho       \otimes\gamma_\rho\gamma_\nu\gamma_\mu P_L,\nonumber\\
 E_H={}&\gamma^\mu P_L\otimes \gamma^\rho\gamma^\nu\gamma_\mu P_L\gamma_\nu\gamma_\rho -(D-2)^2O_{LL},
 \label{eq:appBevanescent}
\end{align}
and
\begin{align}
 K_{\rm pole}^{(1,1)} =&\frac{1}{\epsilon^2}\bigg[ \hat\gamma^\mu P_L\otimes \hat\gamma_\mu\left(-\frac{76}{9}P_L+\frac{70}{9}P_R\right)+\frac43\hat\gamma^\mu P_R\otimes \hat\gamma_\mu(P_R-P_L) \nonumber\\
 &+\frac16\hat\gamma^\mu\bar\gamma^\nu\bar\gamma^\rho P_L
 \otimes\hat\gamma_\mu\bar\gamma_\nu\bar\gamma_\rho P_L+\hat\gamma^\mu\hat\gamma^\nu\bar\gamma^\rho \left(\frac16P_L-2P_R\right) \otimes\hat\gamma_\mu\hat\gamma_\nu\bar\gamma_\rho(P_L-P_R) \nonumber\\
 &+\frac23\hat\gamma^\mu\hat\gamma^\nu\hat\gamma^\rho P_L \otimes\hat\gamma_\mu\hat\gamma_\nu\hat\gamma_\rho(P_L-P_R) \bigg]+\frac{1}{\epsilon}\bigg[ \bar\gamma^\mu P_L\otimes \bar\gamma_\mu\left(\frac{61}{12}P_L-\frac{10}{3}P_R\right) \nonumber\\
 &+\frac{10}{3}\bar\gamma^\mu P_R\otimes \bar\gamma_\mu(P_R-P_L)+\hat\gamma^\mu P_L\otimes \hat\gamma_\mu\left(\frac74P_L-\frac{11}{3}P_R\right) \nonumber\\
 &-\hat\gamma^\mu P_R\otimes \hat\gamma_\mu\left(\frac43P_L+\frac{10}{3}P_R\right)+\frac38\hat\gamma^\mu\bar\gamma^\nu\bar\gamma^\rho P_L \otimes\hat\gamma_\mu\bar\gamma_\nu\bar\gamma_\rho P_L \nonumber\\
 &+\frac{17}{12}\hat\gamma^\mu\bar\gamma^\nu\bar\gamma^\rho P_R \otimes\hat\gamma_\mu\bar\gamma_\nu\bar\gamma_\rho P_R+\hat\gamma^\mu\hat\gamma^\nu\bar\gamma^\rho P_L \otimes\hat\gamma_\mu\hat\gamma_\nu\bar\gamma_\rho \left(\frac38P_L-\frac1{12}P_R\right) \nonumber\\
 &+\hat\gamma^\mu\hat\gamma^\nu\bar\gamma^\rho P_R \otimes\hat\gamma_\mu\hat\gamma_\nu\bar\gamma_\rho \left(-\frac56P_L+\frac{17}{12}P_R\right)+\frac7{24}\hat\gamma^\mu\hat\gamma^\nu\hat\gamma^\rho P_L \otimes\hat\gamma_\mu\hat\gamma_\nu\hat\gamma_\rho P_L \bigg].
 \label{eq:appBkpole}
\end{align}
Here, $\bar\gamma^\mu$ and $\hat\gamma^\mu$ denote the four- and $(D-4)$-dimensional components of $\gamma^\mu$, respectively.
Note that the $1/\epsilon^2$ terms contain only evanescent tensors and thus generate at most single poles when inserted into the Born contribution.

We verify the counterterm vertices by repeating the matching calculation for another momentum configuration,
\begin{equation}
 p_1=q_1,\quad p_2=0,\quad p_3=q_2,\quad p_4=q_1-q_2,\quad \text{with}\quad  q_1^2=q_2^2=(q_1-q_2)^2=-Q^2,
 \label{eq:appBkinematicscheck}
\end{equation}
and obtain identical results.

\vspace{1.0cm} 
{\bf Acknowledgments}
This work was supported by the National Natural Science Foundation of China (NSFC) under the Grants No. 12205061, 12622504. The work of LBC was also supported by the Guangdong Basic and Applied Basic Research Foundation under grant No. 2025B1515020009.
\vspace{1.0cm}
% References verified against INSPIRE HEP; reusable BibTeX: tau_references_inspire.bib.

\end{document}